\documentclass[aps, prd, twocolumn,  amsmath, floats,floatfix, superscriptaddress, nofootinbib]{revtex4-2}

\pdfoutput=1

\usepackage{graphicx}
\usepackage{amssymb,amsmath,latexsym}
\usepackage[colorlinks=true,linktocpage=true,linkcolor=blue,citecolor=orange,urlcolor=blue]{hyperref}
\usepackage{subfigure}
\usepackage{float}
\usepackage{epsfig}
\usepackage{amsfonts}
\usepackage{slashed}
\usepackage[utf8]{inputenc}
\usepackage{epstopdf}
\usepackage{color}
\usepackage[usenames,dvipsnames]{xcolor}
\usepackage{ulem}
\usepackage{comment}
\usepackage{booktabs}
\usepackage{float}
\usepackage{dblfloatfix}
\usepackage{placeins}

\begin{document}

\title{
Twin stars with a spin condensate
}
 
\author{William R. Tavares} \email{w.tavares@unesp.br}
%\affiliation{Departamento de F\'{\i}sica Te\'orica, Universidade do Estado do Rio de Janeiro, 20550-013 Rio de Janeiro, RJ, Brazil.}
\affiliation{CFisUC, Department of Physics, University of Coimbra, P-3004 - 516 Coimbra, Portugal}
\affiliation{Instituto de F\'{i}sica Te\'orica, Universidade Estadual Paulista,
Rua Dr. Bento Teobaldo Ferraz, 271 - Bloco II - 01140-070 S\~ao Paulo, SP, Brazil}
 
\author{Pedro Costa}\email{pcosta@uc.pt}
\affiliation{CFisUC, Department of Physics, University of Coimbra, P-3004 - 516 Coimbra, Portugal}

\author{Constança Providência}\email{cp@uc.pt}
\affiliation{CFisUC, Department of Physics, University of Coimbra, P-3004 - 516 Coimbra, Portugal}

 \begin{abstract} 
 The two-flavor Nambu--Jona-Lasinio model with a vector and a tensor term is considered to study hybrid stars and determine under which conditions twin stars arise. A spin condensate is formed after the chiral condensate dissolves. The spin condensate stiffens the equation of state,  creating the necessary conditions for  an independent stable branch of hybrid stars with a  spin-polarized quark core.  With an adequate choice of the strength of the vector channel,  maximum mass configurations on the order of two-solar masses are generated. The strength of the vector and the tensor couplings defines the mass of the twin stars: twin stars with a smaller mass are produced by either a smaller vector coupling or a large tensor coupling.
%the smaller the coupling, the smaller the mass of the twin stars.

\end{abstract}

\maketitle

%%%%%%%%%%%%%%%%%%%%%%%%%%%%%%%%%%%%%%%%%%%%%%%
\section{Introduction}

The study of the QCD phase diagram under extreme conditions continues to be one of the most challenging open problems today \cite{Borsanyi:2025ttb}. In regions of the phase diagram with low temperatures and low chemical potentials, hadronic matter prevails; in regions with high temperatures and low chemical potentials, we have the quark-gluon plasma. The regions of low temperatures and high densities are the ones that are least understood. They remain inaccessible to first-principles calculations such as lattice QCD, owing to the sign problem, but can be explored with effective models such as the Nambu$-$Jona-Lasinio (NJL) model. 
The NJL model belongs to the class of effective models of quantum relativistic field theory and, more specifically, to the class of four-fermion contact interaction models in which chiral symmetry is dynamically broken.
In the limit $T\to0$, the NJL model plays an important role in the study of compact stars.

The study of strongly interacting quark matter subject to rotation and spin polarization  has been an important research topic in the context of non-central heavy-ion collisions \cite{STAR:2022fan,ALICE:2019aid} and plays an interesting research role in effective models \cite{Jiang:2016wvv,Chernodub:2016kxh,Nunes:2024hzy,Farias:2025vss,Singha:2025bda} and lattice QCD \cite{Braguta:2025ddq,Braguta:2021jgn}. Quark spin  condensate may become relevant at large chemical potential \cite{Tatsumi:2000pz}. Previous works \cite{Tatsumi:2004at,Nakano:2003he,Maedan:2007at} have explored this possibility using axial-vector interactions, while a similar spin condensate mechanism can arise from a tensor interaction in the NJL model. In \cite{Nakano:2003he} the authors showed that while the axial-vector spin condensate$(\langle \bar{\psi}\gamma_5 \gamma^{i} \psi \rangle)$ requires quarks to have a  non-zero dynamical mass, the spin condensate can emerge even when the dynamical mass of the quarks vanishes ($M\to0$  in the chiral limit). 
The tensor interaction can generate such a spin condensate \cite{ Bohr:2013mya, Matsuoka:2016bda}, which can be interpreted as a dynamically induced anomalous magnetic moment of quarks \cite{Ferrer:2013noa}. 

Earlier studies suggest that a spin-condensed phase may appear at a sufficiently large chemical potential \cite{Tsue:2012jz,Matsuoka:2016bda,Matsuoka:2018huq}. 
The tensor condensate competes with the chiral condensate but may coexist with color superconductivity. In fact, previous calculations found no coexistence between the chiral and tensor condensates, whereas the tensor condensate and the two-flavor color-superconducting gap may coexist at low temperature and high chemical potential \cite{Matsuoka:2016bda,Matsuoka:2016ufr}. 
It has also been shown that tensor condensation may lead to spontaneous magnetization of dense quark matter, particularly if quarks possess an anomalous magnetic moment \cite{Tsue:2015}. This provides a possible microscopic connection between spin-polarized quark matter and strong magnetic fields. The physical conditions required for tensor condensation may occur inside neutron stars and magnetars. 

%\textbf{ENUMERAR CONSTRAINTS}\\ 
An equation of state (EoS) that attempts to describe compact stars is subject to observational constraints.
In particular, the existence of massive neutron stars with \(M\simeq 2\,M_\odot\) or above, such as the pulsars 
PSR J1614-2230  \cite{Demorest2010,Fonseca2016,Arzoumanian2017,Mendes:2026svw}, PSR~ J0348-0432 %($M = 2.01 \pm~ 0.04~ M_{\odot}$) 
\cite{Antoniadis2013}, PSR J0740+6620 %($M = 2.08 \pm~ 0.07~ M_{\odot}$  
\cite{Fonseca:2021wxt,Miller:2021qha,Riley:2021pdl,Salmi:2024aum} for which the most up-to-date mass-radius measurement is for the  radius $12.49_{-0.88}^{+1.28}$ km and the mass $2.073_{-0.069}^{+0.069} M_{\odot}$ \citep{Salmi:2024aum}, and the black-widow pulsar PSR J1810+1714 %with a mass $M = 2.13 \pm~ 0.04~ M_{\odot}$  
\cite{Romani:2021xmb} and PSR J0952-0607 %with a mass $M = 2.35 \pm~ 0.11~ M_{\odot}$
\cite{Romani:2025ytn} constrain the stiffness of the hadronic EoS and the possible presence of exotic matter within neutron stars, including hyperons, a kaon condensate, or quark matter. The recent observation of a low mass compact object within the supernova remnant HESS J1731-347 \cite{Doroshenko:2022nwp} also  raises many questions about its nature.
In addition to these objects, there is presently a  vast amount of observational data available that will be important to  constrain the EoS of baryonic matter. NICER has made available information on the pulsars PSR J0030+0451 \cite{Riley:2019yda,Miller2019,Vinciguerra_2024}, PSR J0437–4715 (J0437) \citep{Choudhury:2024xbk}, whose mass $1.418\pm0.044\,M_\odot$ was determined via radio timing \citep{Reardon_2024}, and PSR J0614-3329 \cite{Mauviard:2025dmd,Miller:2026vpr}. From the gravitational wave detectors, information from GW170817 obtained by the LIGO-Virgo Collaboration \cite{LIGOScientific:2018cki} also puts strong constraints.

Of particular interest are twin stars because they  may indicate the occurrence of a quark core inside the neutron star. Twin stars are stable compact stars with approximately the same mass but different radii. These configurations can arise when the EoS of dense matter exhibits a strong first$-$order phase transition, for example, between hadronic matter and quark matter \cite{Gerlach:1968zz,Glendenning:1998ag,Schertler:2000xq,Benic:2014jia}. In such a scenario, the mass–radius sequence may have two stable branches separated by an unstable region.
One of the branches corresponds  essentially to  hadronic stars, while the other corresponds to hybrid stars with a core of exotic matter.
The eventual existence of twin stars would constitute a possible observational signature of a phase transition within neutron stars. For the same gravitational mass, a considerable difference in radius would reflect very different internal structures and compositions. In \cite{Matsuoka:2016bda,Matsuoka:2018huq}, it was shown that the inclusion of a tensor term in the NJL Lagrangian could give rise to twin stars under some conditions, however, two solar mass configurations were not obtained. In the present study, we aim to reexamine this scenario and investigate under which conditions it is possible to obtain twin stars while simultaneously describing two solar mass stars.
The present paper is organized in the following way: after the introduction of the formalism, the chiral and spin condensates are studied at $T=0$ as a function of the baryonic chemical potential, the EoS for the hybrid stars is built considering a Maxwell construction,  the mass$-$radius curves are calculated and discussed, and some conclusions are drawn.
\section{Model details}
Our hybrid star description will be carried out using a two-model approach, a relativistic mean field (RMF) model including nucleons and leptons for the hadronic phase, and the  NJL model  with two flavors including a vector  and a tensor term, for the quark phase. In the following, we briefly present both models.
\subsection{NJL model}
The NJL Lagrangian density with flavor $SU(2)$ and color $SU(3)$ symmetry is  %along  with the $\beta$ equilibrium and  charge neutrality conditions on the system is
\begin{align}
\begin{split}
\mathcal{L}_{\text{total}} &= \mathcal{L}_{\text{NJL}} + \mathcal{L}_T + 
%\mathcal{L}_e + \mathcal{L}_D+
\mathcal{L}_V+\mathcal{L}_e,
\end{split}\label{Ltotal}
\end{align}
where each term of the total Lagrangian is given by
\begin{align}
\begin{split}
\mathcal{L}_{\text{NJL}} &= \bar{\psi} i \gamma^\mu \partial_\mu \psi
+ G \big \{ (\bar{\psi} \psi)^2 + (\bar{\psi} i \gamma^5 \vec{\tau} \psi)^2 \big \} \\
\mathcal{L}_T &= -\frac{G_t}{4} \big \{ (\bar{\psi} \gamma^\mu \gamma^\nu \vec{\tau} \psi) \cdot
(\bar{\psi} \gamma_\mu \gamma_\nu \vec{\tau} \psi) \\
& \qquad + (\bar{\psi} i \gamma^5 \gamma^\mu \gamma^\nu \psi)
(\bar{\psi} i \gamma^5 \gamma_\mu \gamma_\nu \psi) \big \}, \\
%\mathcal{L}_D &= \mu \psi^\dagger \psi 
%+ \lambda \bigg \{ \psi^{\dagger}_{e} \psi_e + \frac{1}{3} \psi^{\dagger}_{d} \psi_d - \frac{2}{3} \psi^{\dagger}_{u} \psi_u \bigg \},\\
\mathcal{L}_V &= -G_v\left(\bar{\psi}\gamma^{\mu}\psi\right)^2,\\
\mathcal{L}_e &= \bar{\psi}_e i \gamma^\mu \partial_\mu \psi_e, \nonumber
\end{split}
\end{align}
\noindent where $
\psi = \begin{pmatrix} \psi_u \\ \psi_d  \end{pmatrix}
$
are the quark fields for the up quark $\psi_u$ and  the down quark $\psi_d$, respectively; and $\tau_i \; (i = 1,2,3)$ are the Pauli matrices. The usual two-flavor NJL Lagrangian is given by $\mathcal{L}_{NJL}$ with scalar and pseudoscalar interaction channels, in which $G$ is the coupling constant. The tensor interaction, in turn, is given by $\mathcal{L}_T$ with $G_t$ being the tensor coupling constant \footnote{In other papers, the term $\mathcal{L}_T$ is sometimes written using $\sigma^{\mu \nu} = \frac{i}{2} [\gamma^\mu, \gamma^\nu]$.
It means that the interaction does not contain terms $\mu = \nu$.
Therefore, in our notation, we do not consider terms $\mu = \nu$.}. The repulsive vector interaction in our extended model is given by $\mathcal{L}_V$, where $G_v$ is the vector coupling constant.
For simplicity, in this work, we ignore the current quark mass and the electron mass.
%The Lagrangian term for the inclusion of $\beta$-equilibrium corresponds to $\mathcal{L}_e$, while the term $\mathcal{L}_D$ controls the densities,  and the variables $\mu$ and $\lambda$ are the quark chemical potential. The parameter  $\lambda$ will be identified as the electron chemical potential after optimization of the thermodynamic potential.
%
%
%%%
\begin{figure*}[htb]
\center
\includegraphics[width=0.35\textwidth]{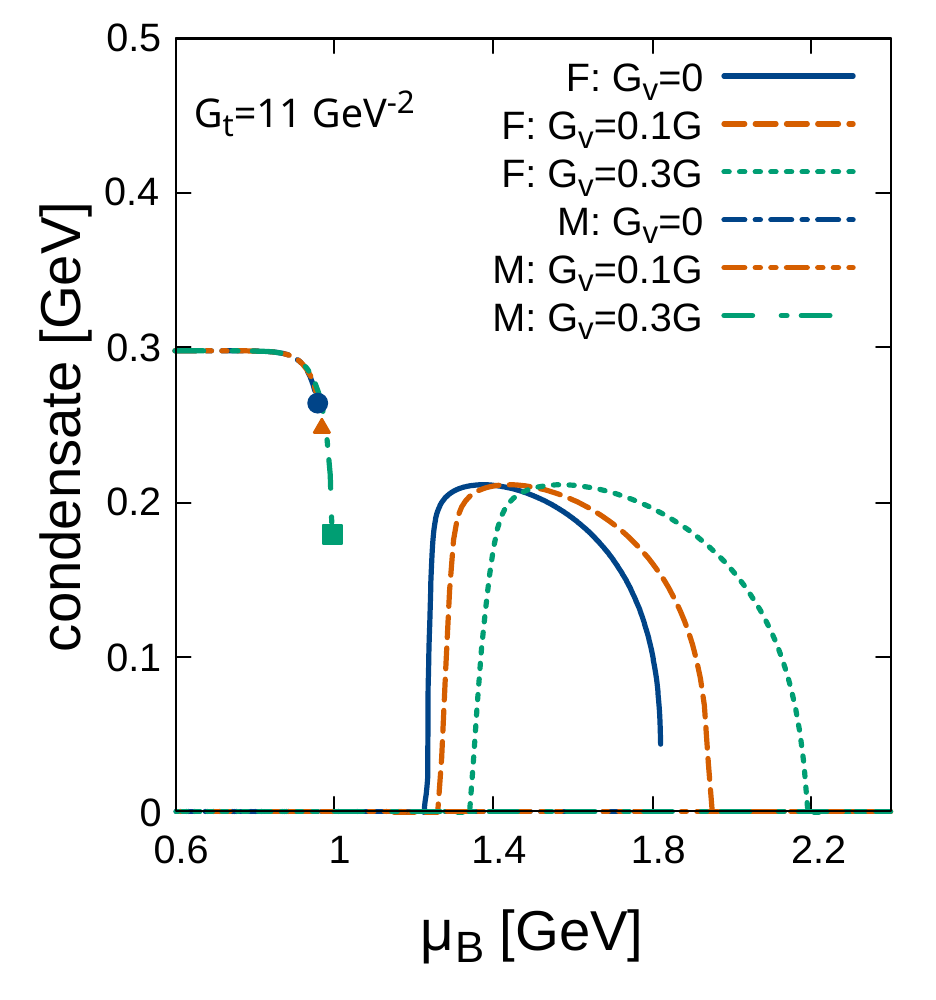}
\hspace*{-1.59cm}\includegraphics[width=0.35\textwidth]{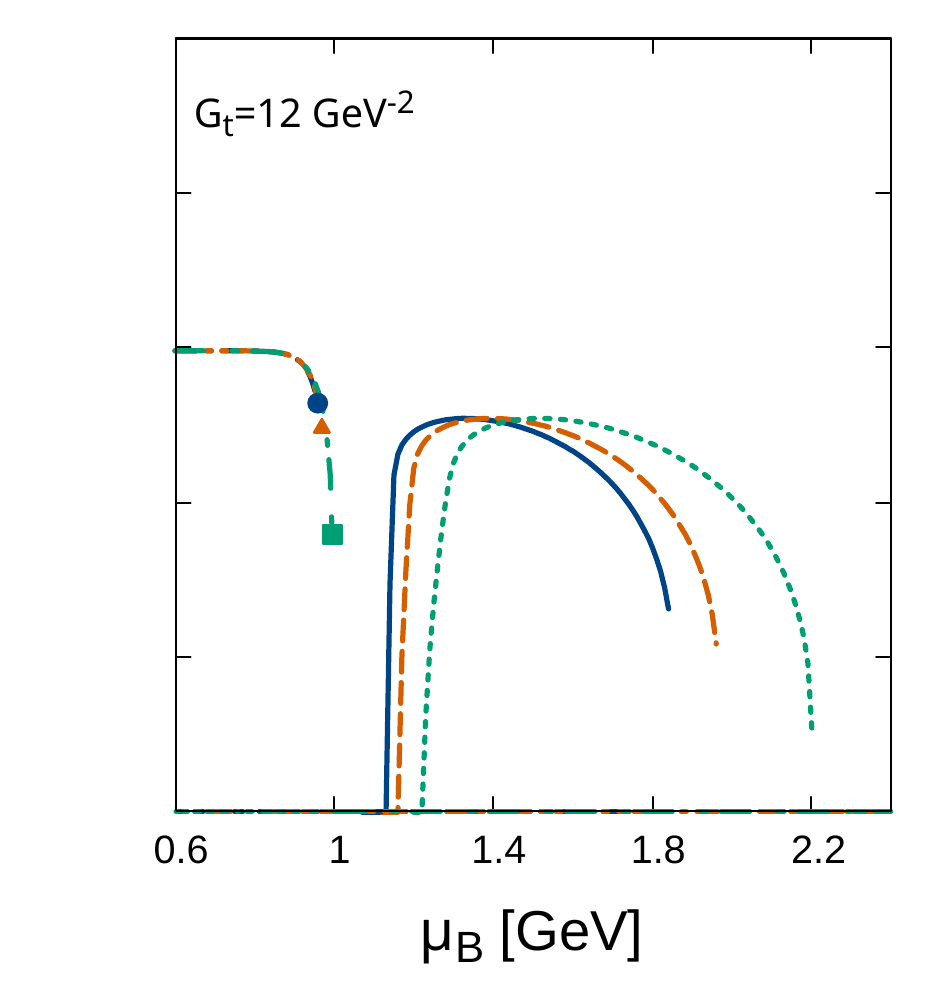}
\hspace*{-1.7cm}
\includegraphics[width=0.35\textwidth]{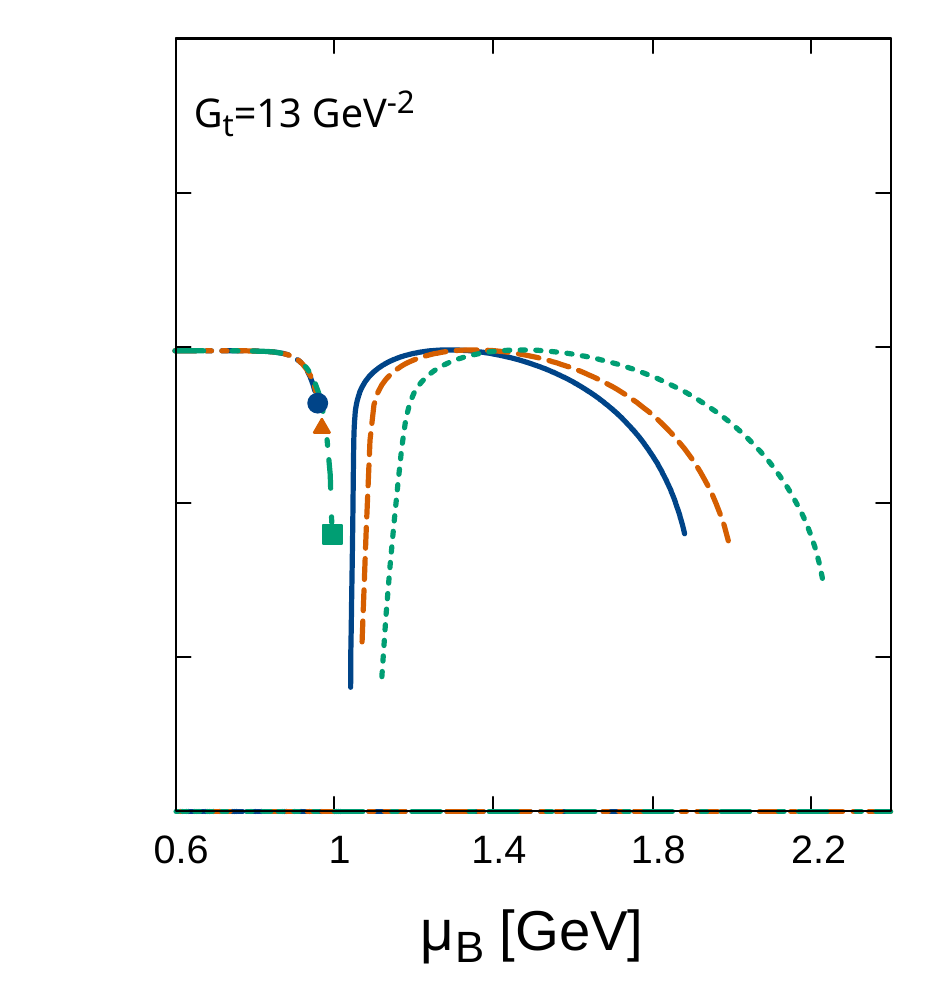}
 \caption{Chiral, $M$ and spin, $F$, condensates as a function of the chemical potential for different values of vector coupling $G_v$ and tensor coupling $G_t$. The %\sout{red point, the triangle, and the purple triangle} 
  blue dot, camel triangle and green square indicate where the chiral condensate suffers a first order phase transition for $G_v/G=0,\, 0.1$ and $0.3$ for each tensor coupling, respectively.}
  \label{cond}
\end{figure*}
%%%

\begin{figure*}[htb]
% \center
\begin{tabular}{c}
\subfigure{\includegraphics[width=0.35\textwidth]{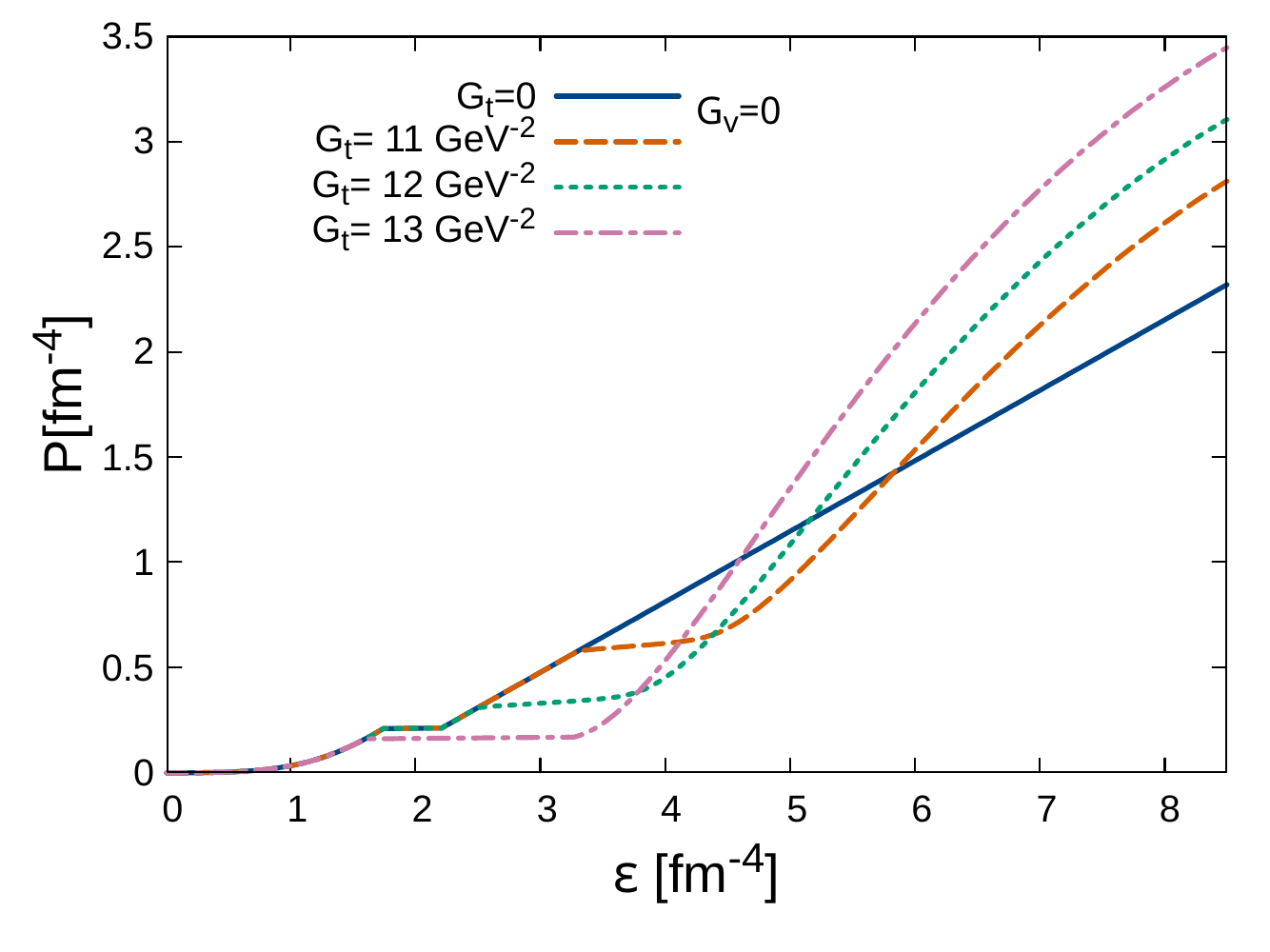}}
\hspace*{-1.25cm}
\subfigure{\includegraphics[width=0.35\textwidth]{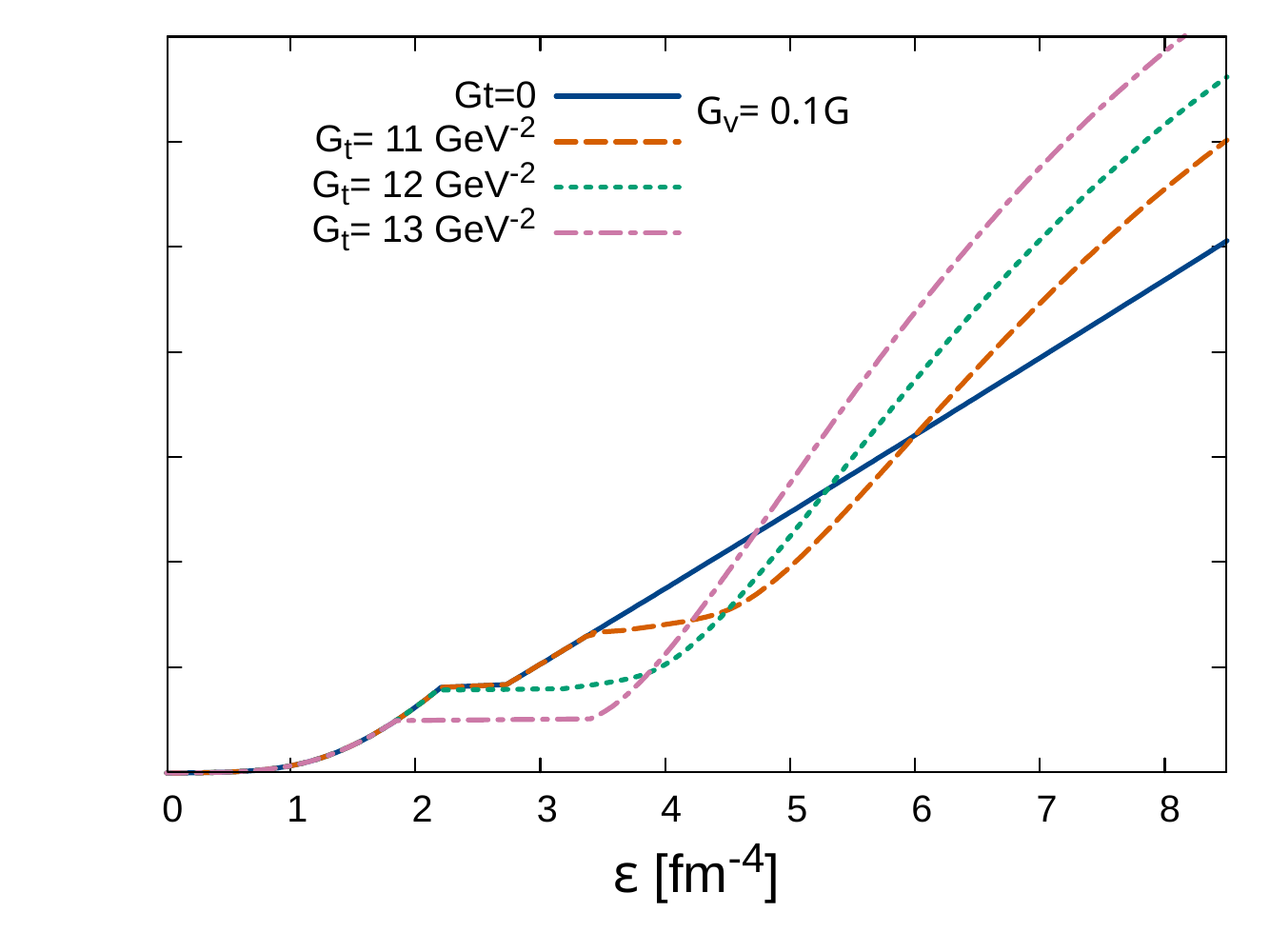}}
\hspace*{-1.25cm}
\subfigure{\includegraphics[width=0.35\textwidth]{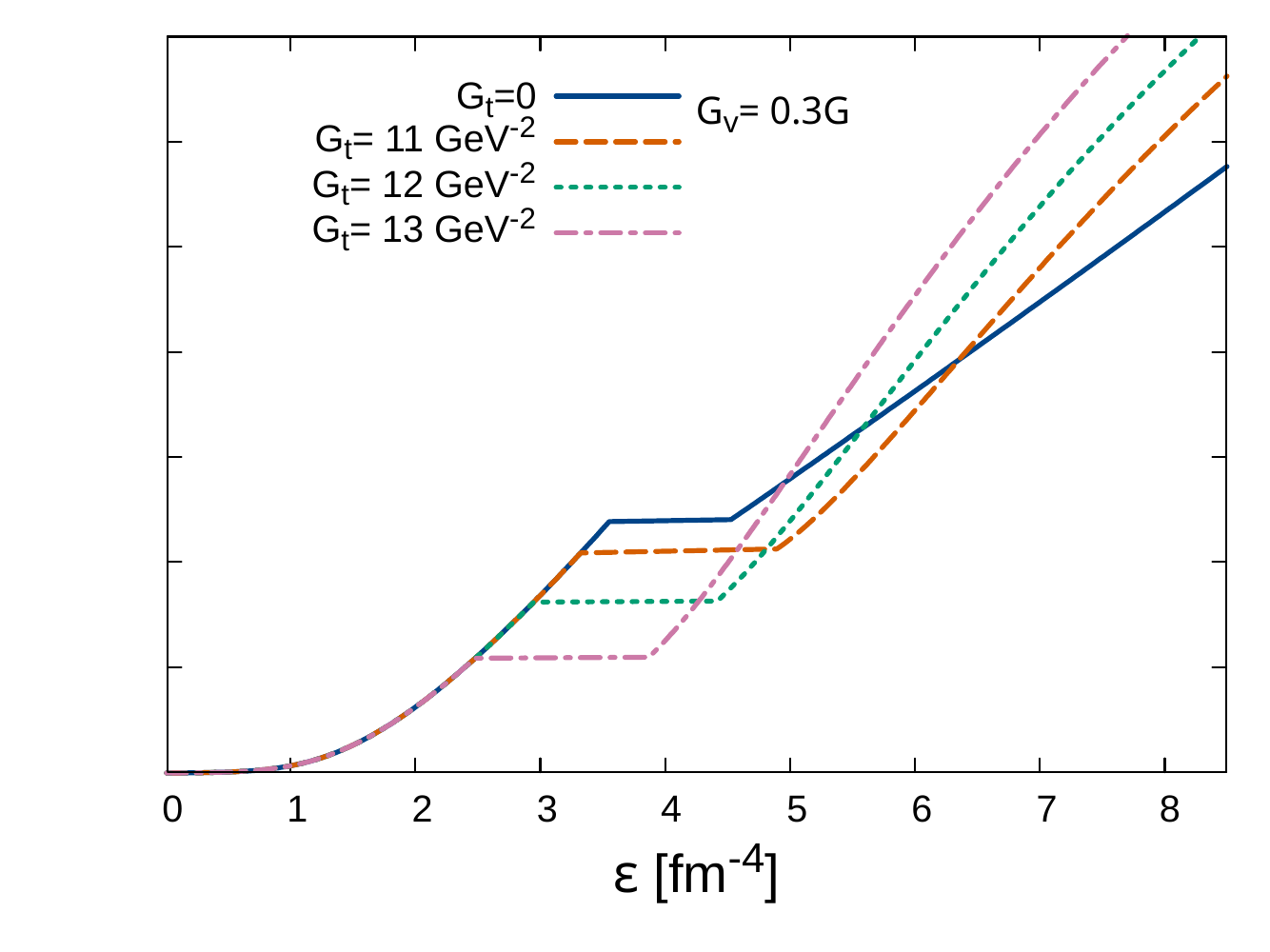}}
%\subfigure{\includegraphics[width=0.4\textwidth]{EOS_Gv05.pdf}}
\end{tabular}
 \caption{Equation of state for $G_v/G=0.,\, 0.1,\, 0.3$, respectively in panels left, middle and right. For each value of $G_v$, four values of $G_t$ have been considered, 0, 11, 12, and 13 GeV$^{-2}$. The horizontal segments identify the phase transition and the energy density jump.}
  \label{eos}
\end{figure*}
%%%%%%

%%%%%%%%%%%%%
\begin{figure*}[t]
 \centering
\subfigure{\includegraphics[width=0.35\textwidth]{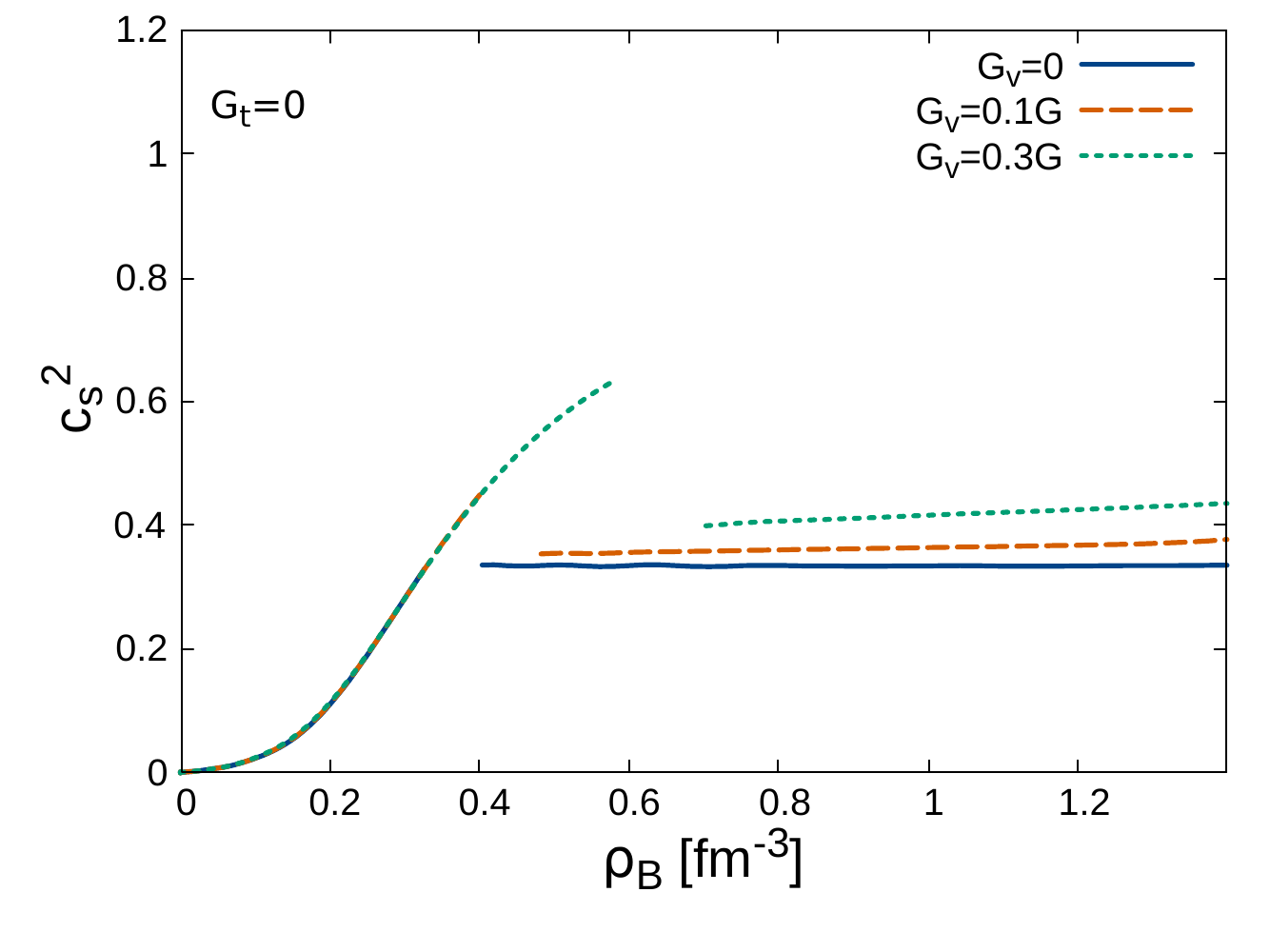}}
\hspace*{-1.21cm}\subfigure{\includegraphics[width=0.35\textwidth]{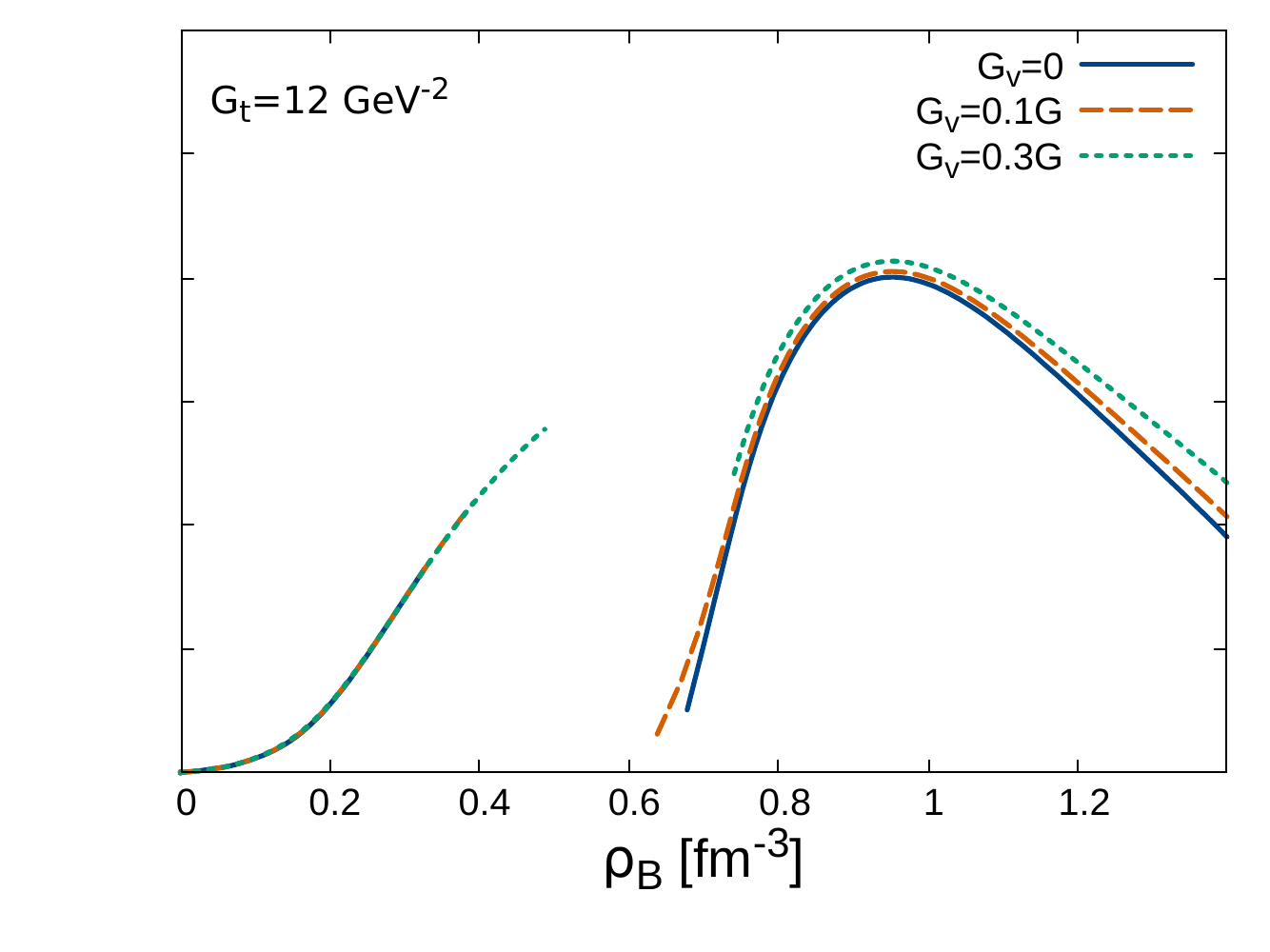}}
\hspace*{-1.21cm}\subfigure{\includegraphics[width=0.35\textwidth]{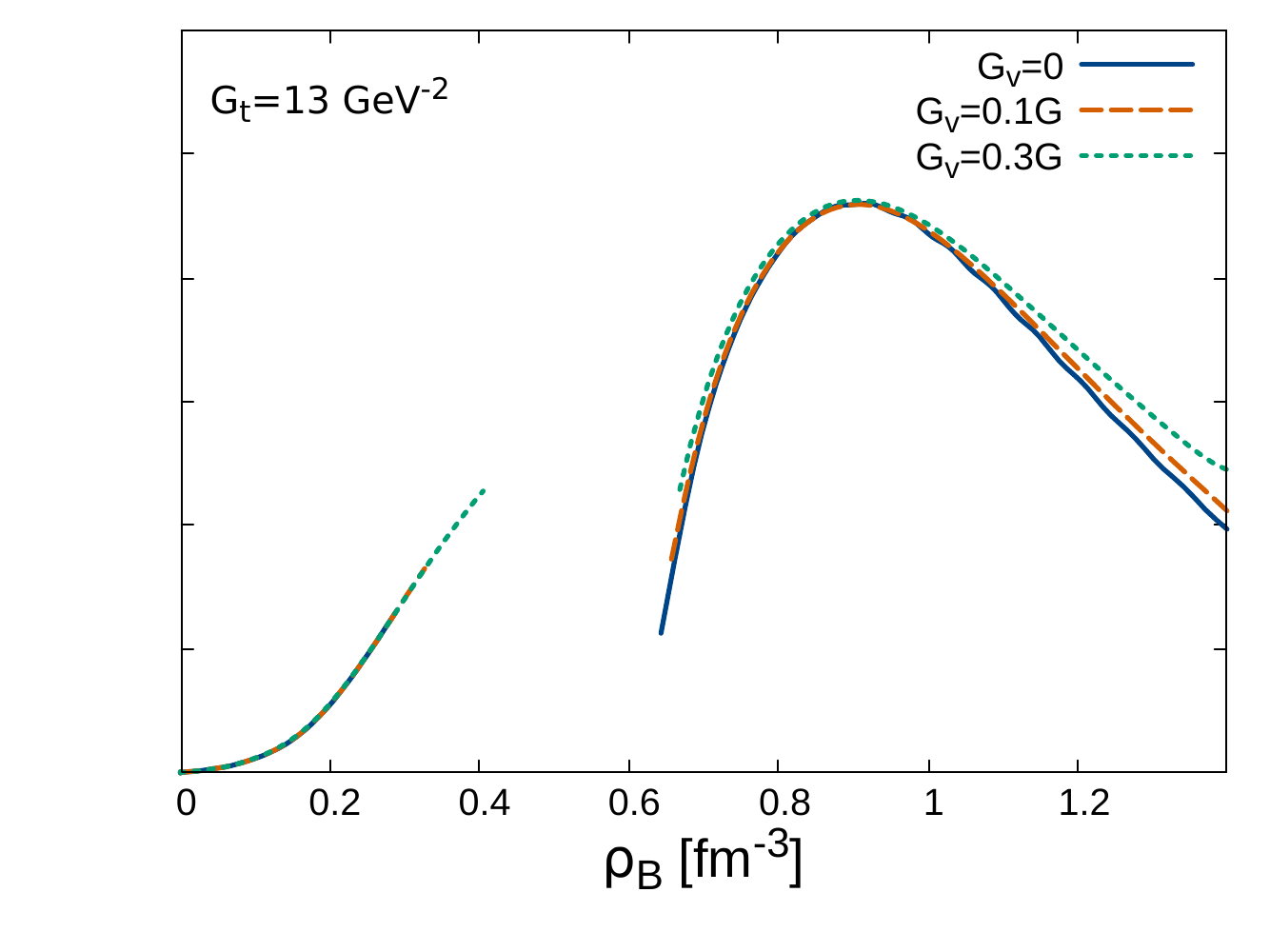}}
 \caption{Speed of sound for $G_t=0, \, 12, \, 13$ GeV$^{-2}$ (left, middle and right). For  each case we consider $G_v/G=0,\, 0.1$ and 0.3.  }
  \label{cs2}
\end{figure*}
%%%%%%%%%%%

We will consider in $\mathcal{L}_T$ the term $(\bar{\psi} \gamma^1 \gamma^2  \tau_3 \psi)^2$, which means that this interaction will induce condensates with spin alignment in the $z-$direction. We can work in the Dirac representation in order to derive the spin matrix $\Sigma_z = -i \gamma^1 \gamma^2$. The details of such procedures can be seen in Refs. \cite{Matsuoka:2016ufr,Matsuoka:2016bda}.
In the mean-field approximation, the Lagrangian Eq. (\ref{Ltotal}) becomes
\begin{align}
&\mathcal{L}_{\text{MFA}} = \sum_{f=u,d} \bar{\psi}_f \left[ i\gamma^\mu \partial_\mu - M - \hat f F \Sigma_z + \tilde{\mu}_f \gamma^0 \right] \psi_f \nonumber\\&- \frac{M^2}{4G} - \frac{F^2}{2G_t}+ G_v \rho^2 + \bar{\psi}_e \left[ i\gamma^\mu \partial_\mu + \mu_e \gamma^0 \right] \psi_e
\end{align}
where $\hat f=1,-1$ for up and down quarks respectively. Also, we have defined $\rho=\rho_u+\rho_d$ as the summation of densities of up and down quarks. From the mean field-approximation, $M=-2G(\langle\bar\psi_u\psi_u\rangle+\langle\bar\psi_d\psi_d\rangle)$ and $F=-G_t(\langle\bar\psi_u\Sigma_z\psi_u\rangle-\langle\bar\psi_d\Sigma_z\psi_d\rangle)$ where $\langle\bar\psi_f\psi_f\rangle$ and $\langle\bar\psi_f\Sigma_z\psi_f\rangle$ are the quark condensate and spin condensate for each flavor, respectively. For convenience, we will refer to chiral condensate as $M$; in the same way we will refer to $F$ as spin condensate. The thermodynamic potential $\Phi$ is obtained by evaluating the partition function of this model, which gives
\begin{eqnarray}
&&\Phi(M,F,\tilde\mu_u,\tilde\mu_d,\mu_e) = \Phi_q + \Phi_e, \\
&&\Phi_q = N_C \int_{|\vec{p}| \le \Lambda} \frac{d^3 p}{(2 \pi)^3}
\sum_{f = u,d \atop \alpha = \pm 1} \bigg \{ 
\Big ( \epsilon^\alpha - \tilde\mu_f \Big) \theta(\tilde\mu_f - \epsilon^\alpha) - \epsilon^\alpha \bigg \}
\nonumber\\&&+ \frac{M^2}{4 G} + \frac{F^2}{2 G_t}-G_v\rho^2 ,\quad \Phi_e=  - \frac{\mu_e^4}{12 \pi^2},
%&&\Phi_e = 2\int_{-\infty}^\infty \frac{d^3 p}{(2 \pi)^3} \Big ( \epsilon_e - \mu_e \Big ) \theta(\mu_e - \epsilon_e) = - \frac{\mu_e^4}{12 \pi^2},
\end{eqnarray}
 where we have defined $\Phi_q$ and $\Phi_e$ as the thermodynamic potentials for the quarks and electrons, respectively. The inclusion of the vector coupling enforces each quark chemical potential to be shifted $\mu_f\rightarrow \tilde\mu_f=\mu_f-2G_v\rho$ \cite{Buballa:2003qv}. Since this model is non-renormalizable, we have introduced a three-dimensional sharp-cutoff $\Lambda$ in the momentum integrals; however, different prescriptions are also available \cite{Miller:2026oet}, and, in the context of the present work, those methods will be studied in future work.
Moreover, the quark and electron dispersion relations, $\epsilon^{\alpha}$ and $\epsilon_{e}$, are given by
\begin{eqnarray}
\epsilon^\alpha = \sqrt{p_z^2 + \Big ( \sqrt{p_x^2+p_y^2+M^2} + \alpha F \Big ) ^2}, \quad \epsilon_e = p,
\end{eqnarray}
 where we consider a massless electron. 
We  obtain the values of all variables, $(M,F,\tilde\mu_u,\tilde\mu_d,\mu_e)$ by extremizing the thermodynamic potential, i.e.,  imposing $ \frac{\partial \Phi}{\partial M}=0,$ $\frac{\partial \Phi}{\partial F}=0,$  $\frac{\partial\Phi}{\partial\mu_e}=0$, and for  $i=u,d$,  $ \tilde\mu_i - \mu_i+2G_v\rho=0$, and the $\beta$-equilibrium conditions $\mu_i=\frac{1}{3}\mu_B-q_{i}\mu_e$, where $q_i$ is the electric charge of quark $i$. 
%
%\begin{eqnarray}
%&&    \frac{\partial \Phi}{\partial M}=0, \label{gapM}\\
%&&    \frac{\partial \Phi}{\partial F}=0,\label{gapF}\\
%&&    \tilde\mu_i - \mu_i+2G_v\rho=0, \quad i=u,d\\
%&&    \frac{\partial\Phi}{\partial\mu_e}=0.
%\end{eqnarray}
%
The thermodynamic potential allows us to evaluate the pressure, $P=-\Phi(M,F,\tilde \mu_u,\tilde \mu_d,\mu_e)$. However, to ensure the pressure starts from zero, i.e., from the vacuum, we will adopt, as in Ref.  \cite{Matsuoka:2016bda}, the definition of the normalized pressure $P_N=-\Phi(M,F,\tilde \mu_u,\tilde \mu_d,\mu_e)+\Phi(M_0,F_0,0,0,0)$, where $M_0$ and $F_0$ are the vacuum values of the chiral and spin condensates. The energy density is straightforwardly obtained by the relation $\varepsilon=-P_N+\mu_B\rho_B$, by defining $\rho_B$ and $\mu_B$ as the baryonic density and baryonic chemical potential.
%
%\textcolor{magenta}{Comentar algo sobre a EoS dos hadrons}

\subsection{Hadron EoS}
The hadronic EoS is described within an RMF framework, including density dependent couplings in the Lagrangian density. We consider the DD2 parametrization introduced in \cite{Typel:2009sy}. In \cite{Fortin:2016hny}, the properties of this model were discussed, and it was shown that it satisfies several essential properties:  it describes stars with a mass above two solar masses, satisfies constraints from chiral effective field theory calculations for the low-density EoS of neutron matter \cite{Hebeler:2013nza,Gandolfi:2011xu}, and has nuclear matter properties compatible with various nuclear constraints, as discussed in \cite{Fortin:2016hny} (see Table V). The DD2 EoS is a  stiff one, favoring a transition to deconfined quark matter.
\section{Results}
In the following, we discuss the effects of the vector and tensor terms for different strengths. The chiral and spin condensates are calculated (Sec. \ref{sec:resultsA}), followed by a discussion of the EoS and speed of sound (Sec. \ref{sec:resultsB}). The present  section %\textcolor{purple}{WRT: Section C?} 
is completed by the analysis of the mass$-$radius diagrams and the identification of the mass regions with twin star configurations (Sec. \ref{sec:resultsC}). Twin stars may involve a hadronic star and an hybrid star, or two hybrid stars.
In the first case, twin stars occur when the minimum mass in the stable  quark branch is smaller than the maximum mass in the hadron branch, i.e. $M^{Q,\min}<M<M^{H,\max}$. Within this range, there are two stable configurations, one in the hadron branch and the other in the quark branch, with
$M_1\approx M_2$ and $R_1\neq R_2$. The second case occurs between hybrid stars with a different quark phase in their center.
We will make use of a 3-dimensional sharp cutoff regularization in the chiral limit, following the parameters of Ref. \cite{CamaraPereira:2016chj}, in which the cutoff is $\Lambda=0.648$ GeV and $G=2.110/\Lambda^2$. In addition, we will treat the tensor coupling $G_t$ and the vector coupling $G_v$ as free parameters,  allowing them to take the values $G_t = 11,\,12,$ and $13~\mathrm{GeV}^{-2}$, and $G_v/G=0,\,0.1,$ and 0.3. We also fixed a bag constant as $B=(0.1\text{ GeV})^{4}$ to avoid  that deconfinement occurs at a density below the chiral symmetry restoration density.

\subsection{Chiral and spin condensates as a function of the chemical potential \label{sec:resultsA}}
%%%%%%

%
%

%
%

In this section, we discuss the appearance of the chiral and spin condensates.  In Fig. \ref{cond}, both condensates are shown as a function of the baryon chemical potential for different values of the vector coupling $G_v$ and tensor coupling $G_t$. The chiral condensate has the same behavior for every value of $G_t$, changing only the location of the chiral first$-$order phase transition as we increase the vector coupling.  %\sout{red point, the triangle, and the purple triangle} 
 The blue dot, camel triangle, and green square show the point where the first$-$order phase transition occurs for $G_v/G=0,\, 0.1$ and $0.3$, respectively, moving to  higher values of $\mu_B$ as $G_v$ increases. This is an expected result: it shows the tendency of a second-order phase transition as we increase $G_v$ \cite{Buballa:2003qv}. On the other hand, the spin condensates are affected by both $G_v$ and $G_t$.

In the first panel, we see that, for fixed $G_t=11$ GeV$^{-2}$ and $G_v=0$, the spin condensate appears at $\mu_B\sim 1.23$ GeV, above the chiral transition ($\mu_B\sim 1.0$ GeV), reaching a peak and then decreasing in value with $\mu_B$. It goes through a first order phase transition to a $F=0$ phase at high $\mu_B$. If we increase the vector coupling to $G_v/G=0.3$, the spin condensate  appears at higher values of $\mu_B$, slightly increasing the baryonic chemical potential range where the condensate is nonzero. In the second panel, we plot results for the tensor coupling  $G_t=12$ GeV$^{-2}$.  We observe an increase in the condensate peak and,   for $G_v=0$, a first$-$order of the phase transition to the $F=0$ phase.
%a change  for $G_v=0$ at high chemical potential in the phase transition to the $F=0$ phase,  from  second to first$-$order.
Furthermore, the transition point shifts toward higher values of the baryonic chemical potential as we increase $G_v$. The same behavior is observed for $G_t=13$ GeV$^{-2}$ (third panel). The tendency for a  first$-$order phase transition from the phase with  $F\neq0$ to the $F=0$ phase is highly strengthened as we increase $G_t$ and smoothed out as we increase $G_v$. 
%In the limiting case $G_t=14$ GeV$^{-2}$ (fourth panel), the highest value of the vector coupling considered $G_v/G=0.5$ is not sufficient to enforce a second order phase transition. 
%\textcolor{purple}{WRT: acho que a sentença a seguir pode ser removida}\sout{We also observe a general tendency of weak first$-$order phase transitions from the $F=0$ to $F\neq 0$ phase at the onset of the spin condensate phase.} 
 All our results for $G_v=0$ are in good agreement with the previous study in Ref. \cite{Matsuoka:2018huq}.
%
%
%
%

%

%%%%%%%%%%%
\begin{figure*}[t]
 \center
\hspace*{-0.0cm}\subfigure{\includegraphics[height=6cm,width=0.3\textwidth]{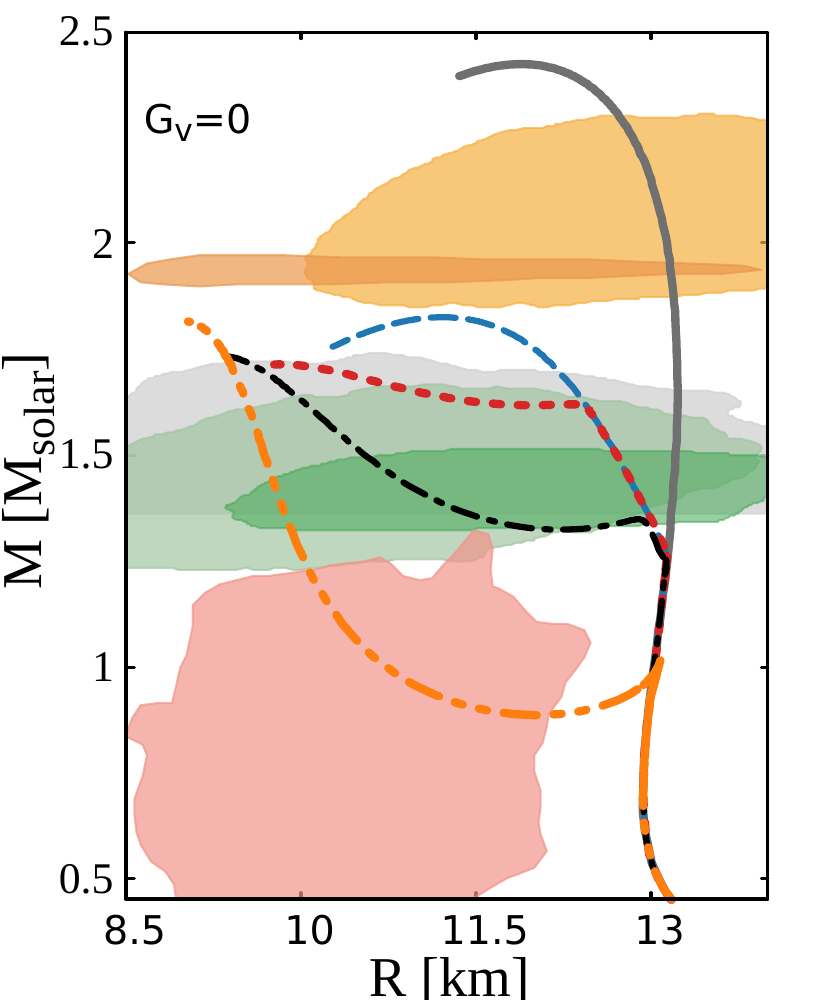}}
\hspace*{-0.6cm}\subfigure{\includegraphics[height=6cm,width=0.27\textwidth]{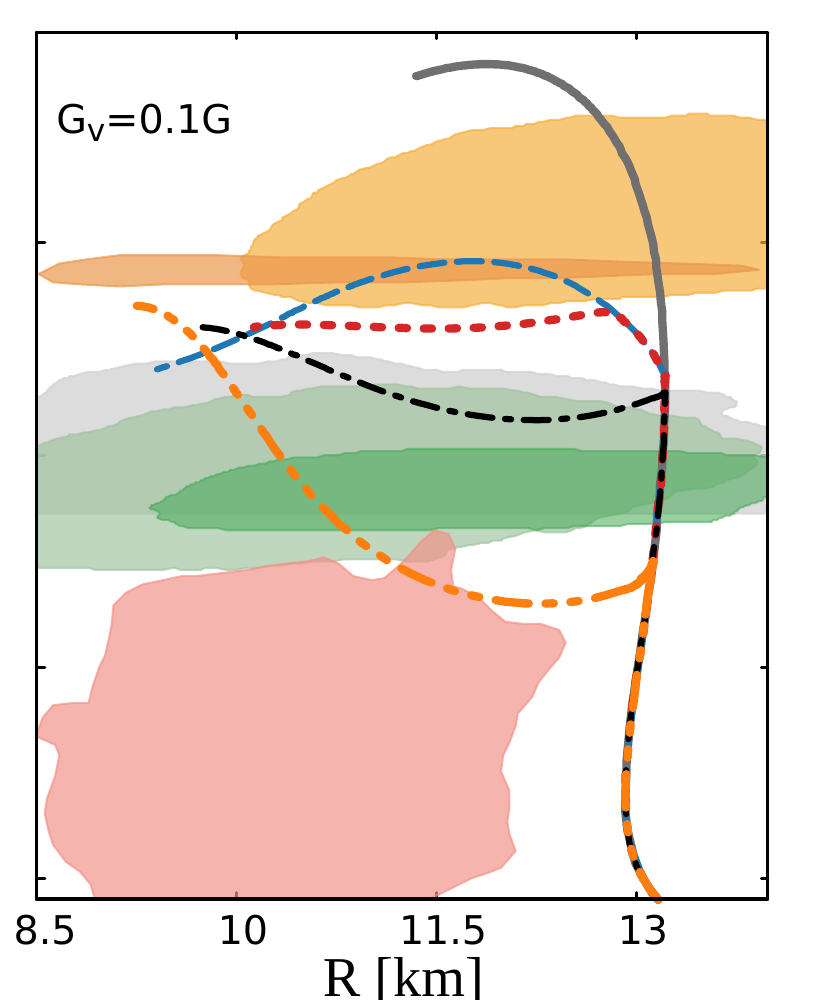}}
\hspace*{-0.67cm}
\subfigure{\includegraphics[height=6cm,width=0.37\textwidth]{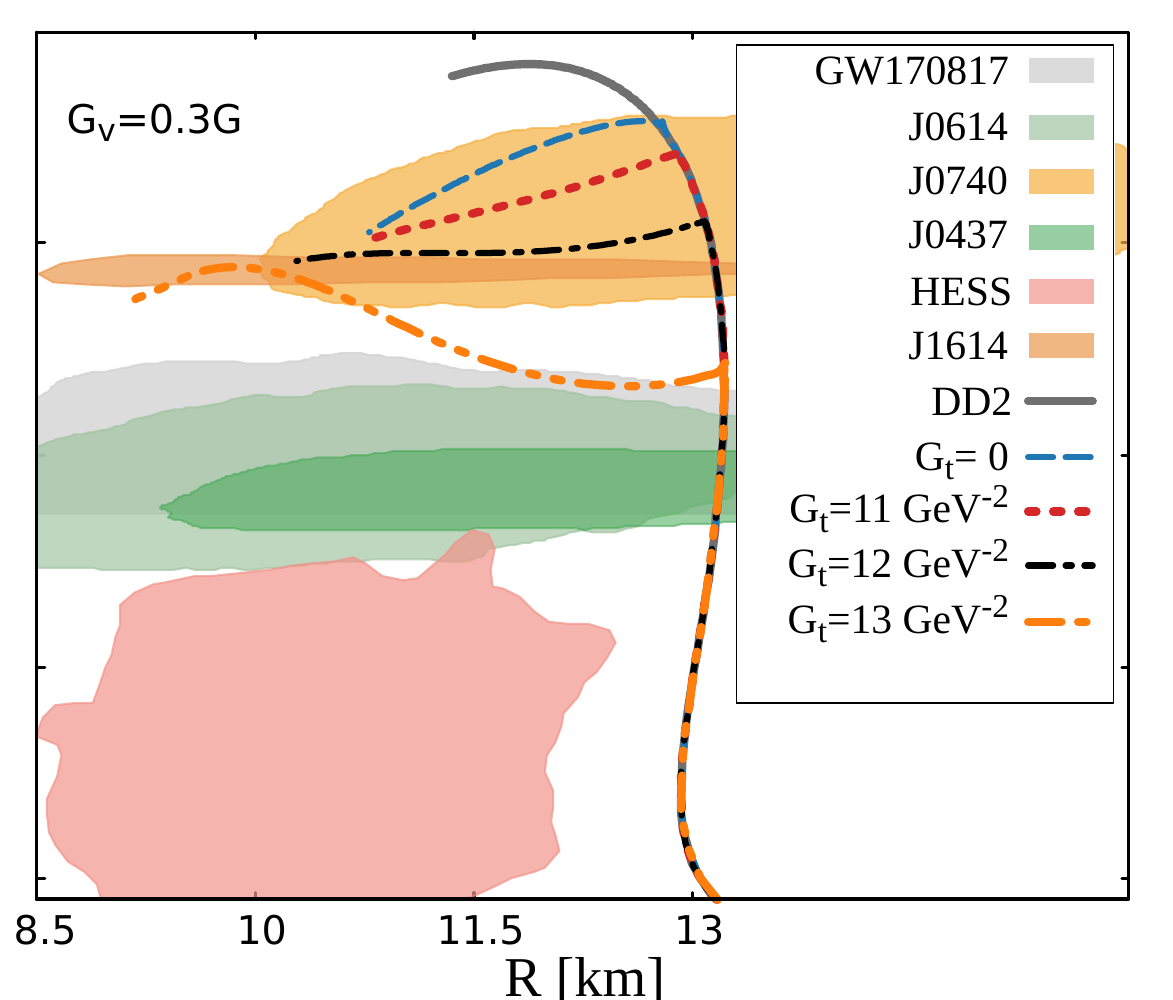}}
%\subfigure{\includegraphics[width=0.4\textwidth]{Gv05.pdf}}
 \caption{Mass radius curves for $G_v/G=0$, 0.1 and 0.3, respectively in panels left, middle and right. For each value of $G_v$,  the values of $G_t=0,$ 11, 12, 13 GeV$^{-2}$ have been considered. The probability distributions correspond to the pulsars J0740+6620 \cite{Salmi:2024aum}, J0614-3329 \cite{Mauviard:2025dmd} and J0437-4715 \cite{Choudhury:2024xbk}, the compact object inside the  supernova remnant HESS J1731-347 \cite{Doroshenko:2022nwp}, and the GW170817 \cite{LIGOScientific:2018cki}.  }
  \label{mxr}
\end{figure*}
%%%%%%%%%%%

%\vfill
%\onecolumngrid
\begin{table*}
\centering
\setlength{\tabcolsep}{7pt}
\renewcommand{\arraystretch}{0.9}
\begin{ruledtabular}
\begin{tabular}{cc ccc ccccc}
\multicolumn{2}{c}{}
& \multicolumn{3}{c}{Hadronic Branch}
& &\multicolumn{4}{c}{Quark Branch} \\
\cline{3-5} \cline{7-10} 
$G_t$ & $G_v$
& $M^{H,\max}$ & $R^{H,\max}$ & $\rho_c^{H,\max}$
&& $M^{Q,\max}$ & $R^{Q,\max}$ & $\rho_c^{Q,\max}$
& $F$   \\ %& $y_d$
%\cline{1-10}

[GeV$^{-2}$] & [$G$]
& [$M_{\odot}$] & [km] & [fm$^{-3}$]
&& [$M_{\odot}$] & [km] & [fm$^{-3}$]
& [GeV] \\
\hline

0  & 0   & 1.25 & 13.13 & 0.34 && 1.82 & 11.21 & 1.06 & 0.00 \\ %\hline%& 0.664
11 & 0   & 1.25 & 13.12 & 0.34 && 1.71 & 9.83  & 1.45 & 0.13\\ %\hline%& 0.660
12 & 0   & 1.24 & 13.12 & 0.33 && 1.73 & 9.36  & 1.49 & 0.15 \\ %\hline % & 0.658
13 & 0   & 0.97 & 13.00 & 0.28 && 1.81 & 9.02  & 1.50 & 0.18 \\ \hline %& 0.651

0  & 0.1 & 1.69 & 13.22 & 0.40 & &1.95 & 11.76 & 0.94 & 0.00  \\ %\hline %&0.664
11 & 0.1 & 1.69 & 13.22 & 0.40 && 1.83 & 12.76 & 0.75 & 0.17 \\ %\hline %&0.664 
12 & 0.1 & 1.64 & 13.22 & 0.39 && 1.80 & 9.68  & 1.44 & 0.16\\ %\hline %&0.655
13 & 0.1 & 1.23 & 13.14 &0.32 && 1.85 & 9.25  & 1.46 & 0.19 \\ \hline %&0.650

0  & 0.3 & 2.27& 12.79 & 0.58 && 2.28 & 12.65 & 0.77 & 0.00 \\ %\hline %& 0.664
11 & 0.3 & 2.21 & 12.90 & 0.55 && 2.21 & 12.89 & 0.78 & 0.19\\ %\hline % & 0.664
12 & 0.3 & 2.05 & 13.08  & 0.49 && 1.98 & 11.10 & 1.06& 0.25
%2.05 & 13.00  & 0.73 & 0.24 
\\ %\hline %&0.663
13 & 0.3 & 1.71 & 13.23 & 0.41 && 1.94 & 9.86  & 1.31 & 0.24 \\ %&0.646

\end{tabular}
\end{ruledtabular}
\caption{Properties of the stars with some reference masses for a given
$G_v$ and $G_t$: the most massive hadronic star with mass $M^{H,\max}$,
radius $R^{H,\max}$ and central density $\rho_c^{H,\max}$; the most
massive hybrid star with mass $M^{Q,\max}$, radius $R^{Q,\max}$ and
central density $\rho_c^{Q,\max}$; the spin condensate at the center
of the most massive stable hybrid star $F$. }
%the down-quark fraction $y_d$;
\label{tab:combined}
\end{table*}

\subsection{Equation of state \label{sec:resultsB}}
Having obtained the $T=0$ behavior of the condensates in the present model, we next discuss the consequences for the properties of hybrid stars, i.e. neutron stars with a core of quark matter. In order to obtain properties such as mass and radius and, in particular,  to determine the mass of the most massive configurations, the Tolman-Oppenheimer-Volkov (TOV) equations \cite{Tolman:1939jz,Oppenheimer:1939ne} need to be integrated. The integration of these equations requires knowledge of the pressure and the energy density.

We describe the hybrid EoS considering the two model approach: for the  outer crust, the BPS EoS \cite{Baym:1971pw} was considered, both the inner crust and the outer core are described by the DD2 RMF model for nuclear matter \cite{Typel:2009sy,Fortin:2016hny},  and the inner core by the NJL quark model, as discussed  in the  previous sections. The phase transition between both phases is obtained using Maxwell construction. This is a reasonable description if the surface tension of quark droplets in hadronic matter is $\gtrsim 40$ MeV/fm$^2$ \cite{Maruyama:2007ey}. 

In Fig. \ref{eos}, the EoS for $G_v/G=$0, 0.1 and 0.3 is plotted in different panels. For each value of $G_v$, we have considered $G_t=$  0, 11, 12 and 13~GeV$^{-2}$ ($G_t=0$ serves as a reference case). These values (except the reference case Gt = 0) were chosen to allow for twin stars. The hadron$-$quark phase transition is characterized by the horizontal segments corresponding to a constant pressure. For larger values of $G_v$, the transition occurs at larger densities: this happens because the quark EoS becomes stiffer.

We first discuss the left panel with $G_v=0$. When the tensor coupling $G_t\le 12$ GeV$^{-2}$, the hadron$-$quark phase transition occurs to a quark phase with no spin condensate. After the hadron$-$quark phase transition, for a finite $G_t$, a weak first$-$order phase transition occurs  to a phase with a finite spin condensate,
%crossover {\color{blue} no limite quiral não deveria ser uma transição de 2ª ordem? o crossover acontece fora do limite quiral} 
followed by a strong stiffening of the EoS. For $G_t\ge 13$ GeV$^{-2}$, the hadron$-$quark phase transition occurs directly to a quark phase with a spin condensate. A similar behavior is observed for $G_v/G=0.1$, except that in this case, the direct transition to a finite spin condensate occurs for 
$G_t\ge 12$ GeV$^{-2}$. Considering the larger value of $G_v/G$, $G_v/G=0.3$,
 the hadron$-$quark phase transition occurs directly to a quark phase with a finite spin condensate.
%, and the larger $G_t$, the smaller the transition density.

We plot the behavior of the speed of sound as a function of density for $G_t=0,$ 11, 12 and 13 GeV$^{-2}$ in Fig. \ref{cs2}. For $G_t=0$ the transition occurs to quark matter in a  chiral symmetric phase, and after the phase transition,  the speed of sound suffers a sudden reduction to a value that is almost density independent and increases with $G_v$. For a finite $G_t$, the speed of sound after a jump increases until the spin condensate peaks and then decreases smoothly. The stiffening of the EoS with the spin condensate is essential for the star to achieve stability in the quark phase, as will be seen in the next section.

\begin{table*}[t]
\begin{ruledtabular}
\begin{tabular}{cc l c cc c cc cc}
$G_t$ & $G_v/G$ & Endpoint & $M$ & $R_<$ & $R_>$ & Pair & $\rho_{B,c}^{<}$ & $F_c^{<}$ & $\Delta R(M)$ & $\Delta M$ \\
$[\mathrm{GeV}^{-2}]$ & & & $[M_\odot]$ & $[\mathrm{km}]$ & $[\mathrm{km}]$ & & $[\mathrm{fm}^{-3}]$ & $[\mathrm{GeV}]$ & $[\mathrm{km}]$ & $[M_\odot]$ \\
\hline
11 & 0.00 & Lower & 1.62 & 11.96 & 12.40 & $Q$--$Q$ & 0.88 & 0.20 & 0.44 & $0.002$ \\
   &      & Upper & 1.62 & 11.73 & 12.31 & $Q$--$Q$ & 0.91 & 0.21 & 0.58 & \\
\hline
12 & 0.00 & Lower & 1.32 & 12.22 & 12.99 & $Q$--$Q$ & 0.77 & 0.24 & 0.77 & 0.03 \\
   &      & Upper & 1.35 & 11.57 & 12.87 & $Q$--$Q$ & 0.83 & 0.25 & 1.30 & \\
\hline
13 & 0.00 & Lower & 0.89 & 12.09 & 12.97 & $H$--$Q$ & 0.71 & 0.28 & 0.88 & 0.12 \\
   &      & Upper & 1.01 & 10.70 & 13.01 & $H$--$Q$ & 0.77 & 0.29 & 2.31 & \\
\hline
11 & 0.10 & Lower & 1.79 & 11.53 & 13.00 & $Q$--$Q$ & 1.00 & 0.21 & 1.47 & 0.02 \\
   &      & Upper & 1.81 & 10.47 & 12.13 & $Q$--$Q$ & 1.26 & 0.17 & 1.66 & \\
\hline
12 & 0.10 & Lower & 1.59 & 12.23 & 13.22 & $H$--$Q$ & 0.81 & 0.25 & 0.99 & 0.05 \\
   &      & Upper & 1.64 & 11.10 & 13.23 & $H$--$Q$ & 0.95 & 0.25 & 2.13 & \\
\hline
13 & 0.10 & Lower & 1.15 & 12.29 & 13.09 & $H$--$Q$ & 0.71 & 0.28 & 0.80 & 0.11 \\
   &      & Upper & 1.26 & 11.10 & 13.14 & $H$--$Q$ & 0.78 & 0.30 & 2.04 & \\
\hline
12 & 0.30 & Lower & 1.98 & 11.41 & 13.13 & $H$--$Q$ & 0.99 & 0.25 & 1.72 & 0.001 \\
   &      & Upper & 1.98 & 11.10 & 13.08 & $H$--$Q$ & 1.06 & 0.25 & 1.98 & \\
\hline
13 & 0.30 & Lower & 1.66 & 12.54 & 13.21 & $H$--$Q$ & 0.73 & 0.30 & 0.67 & 0.05 \\
   &      & Upper & 1.71 & 11.63 & 13.23 & $H$--$Q$ & 0.82 & 0.30 & 1.60 & \\
\end{tabular}
\end{ruledtabular}
\caption{Twin-star configurations at the lower and upper ends of
each reported common mass interval. $R_<$ and $R_>$ denote the smaller and
larger stellar radii at the same gravitational mass $M$, respectively.
The pair designation specifies the phase of the larger-radius star followed
by that of the smaller-radius star ($H$: hadronic; $Q$: hybrid).
$\rho_{B,c}^{<}$ and $F_c^{<}$ refer to the smaller-radius configuration.
The radius separation is $\Delta R(M)=R_>(M)-R_<(M)$ and the mass interval
width is $\Delta M=M_{\mathrm{upper}}-M_{\mathrm{lower}}$.
}
\label{tab:twins}
\end{table*}

\subsection{Mass$-$radius curves \label{sec:resultsC}}
The TOV equations are integrated with the EoS obtained in the previous sections. The mass$-$radius curves obtained were plotted in Fig. \ref{mxr}, together with several observations from  NICER, H.E.S.S., and LIGO/Virgo Collaboration identified in the caption.  In Table \ref{tab:combined}, some of the mass$-$radius properties are identified, in particular, the hadron transition density and the mass and radius of the star with this central density ($\rho^{H,max}_c$, $M^{H, max}$, and $R^{H,max}$); for the quark branch, the mass of the most
massive hybrid star  and the respective radius and central density are identified as  $M^{Q, max}$, $R^{Q,max}$, $\rho_c^{Q,max}$;
%$M^{Q, min}$, $R^{Q,min}$, $\rho_c^{Q,min}$, and  $M^{Q, max}$, $R^{Q,max}$, $\rho_c^{Q,max}$; 
in the last column, the value of the spin condensate at the center of the maximum mass star is also given. Some  information on the twin  star properties is given in  Table \ref{tab:twins}.   This table  identifies the maximum and minimum twin star masses $M$, $M_{upper}$ and $M_{lower}$, their  radius,  and phase, H for hadronic and Q for quark. The central density, $\rho_c^<$, corresponds to the twin-star configuration with the minimum radius $R_<$ in each case, and $F_c^<$ the value of its spin condensate at the center. We also report the mass difference between the minimum mass and the maximum mass twin stars, $\Delta M=M_{upper}-M_{lower}$, and the difference between the minimum mass and maximum mass radii, $\Delta R(M)$.

The relation between $M_{upper}$ and $M_{lower}$  identifies  the existence of twin stars \cite{Glendenning:1998ag,Schertler:2000xq}, i.e. stars that have the same mass but different radii, the smallest radius corresponding to a star in the quark branch.  In fact,  the transition to quark matter may occur with a connected quark branch if the  energy density jump at the transition is not above a critical value \cite{Seidov:1971,Schaeffer:1983, Alford:2013aca}. For the present model, when the phase transition occurs to a chiral symmetric quark phase with no spin condensate, the quark branch is generally stable, and the maximum mass reached and transition mass depend on the value of $G_v$; see the blue dashed lines in the three panels of Fig. \ref{mxr}. For $G_v=0.3$ and $G_t=0$, the quark core is small.

If the transition occurs directly to a spin condensate phase, as is the case for $G_v=0$ and $G_t=13$~GeV$^{-2}$,  or from a chiral symmetric quark phase to a spin condensate as for $G_v=0$ and $G_t=11-12$~GeV$^{-2}$, unstable configurations occur: the mass$-$radius curve presents a cusp at the transition. However, if the spin condensate develops and becomes stronger, the EoS becomes stiffer, and eventually, stable disconnected hybrid star configurations occur. This second situation is characterized by a minimum mass $M_{lower}$ in the quark branch, above which stable hybrid stars occur until a maximum mass is reached, which we identify as $M^{Q, max}$. 

In the present model, twin stars occur if $G_v$ is not too large, and if the tensor term is strong enough so that in the spin condensate phase, the star reaches a  pressure that  allows for stable hybrid stars after an unstable branch. 
The most favorable scenario is obtained with $G_v=0$ and $G_t=13$ GeV$^{-2}$. In this case, stars with a mass between  0.89 and 1.01  $M_\odot$ may occur as twin stars with a radius difference of $\sim 1-2.3$~km. However, these masses are small for neutron stars. Considering $G_t=12$ GeV$^{-2}$, twin stars with a mass $\sim 1.3\,M_\odot$ could exist with a radius difference of $\sim 0.8-1.3$~km. In this case,  the maximum mass hybrid star configuration predicted is 1.73$M_\odot$, which is in tension with the properties of the pulsar PSR J0740+6620. The inclusion of a vector term in the model will allow for more massive stars. Considering $G_v/G=0.3$, it is possible to have twin stars with a mass $\sim 1.98\, M_\odot$  for $G_t=$ 12 GeV$^{-2}$ and a radius difference of $\sim 1.7-2.0$  km, or with a mass   $\sim 1.7\, M_\odot$  for $G_t=$ 13 GeV$^{-2}$, and a radius difference of $\sim 0.7-1.6$ km. For these couplings, the maximum star mass is on the order of $2.05\, M_\odot$ in the first case and 1.94$M_\odot$ in the second case, respectively, for a hadronic and a hybrid star. %In Table \ref{tab:twins}, for each set of parameters $G_v$ and $G_t$, we identify the range of masses for which twins exist and the radius difference between twins; see the last three columns of the table.
In summary: while the twin mass ranges can vary between $~0.1\, M_\odot$ and a marginal value two orders of magnitude smaller, the radius difference may vary between $\sim 500$~m and more than 2 km.

In our model, it is possible to have twin stars between hybrid stars or between a hybrid star and a hadronic star. This depends on the transition density that is regulated by the vector term and on the magnitude of the tensor coupling. Twin stars between hybrid stars were obtained with a  zero vector term that  favors a transition at low densities when the spin condensate has not yet formed, and  a not too large $G_t$. This is the case of $G_t=11, \, 12$ GeV$^{-2}$ for $G_v=0$, and $G_t=11$ GeV$^{-2}$ for $G_v/G=0.1$.

Our present discussion has identified twin configurations for which the low radius star has a spin condensate that will give rise to special properties, such as the generation of strong internal magnetization and a possible  contribution to extreme magnetic fields. However, most of  our results are in tension with the observation of two solar mass stars.  A Bayesian inference is indicated for a parameter space analysis to find scenarios compatible with present observations.
Larger maximum masses may be obtained with the introduction of vector  eight-quark terms to allow for a stiff enough quark EoS and yet an early transition to a quark phase \cite{Ferreira:2020kvu,Ferreira:2021osk,Albino:2025puc}.

The formation of hybrid stars with a spin condensate  may occur within the scenario proposed in \cite{Bombaci:2004mt}, where the authors have discussed the possibility that a hadronic neutron star becomes metastable during accretion from a companion star. As a consequence, a possible conversion to a hybrid may occur, with the mean lifetime of the neutron star depending  on the stellar central density. The signature of this scenario would be the detection of a gamma ray burst after a supernova explosion. 

\section{Conclusions}
An NJL model including a tensor term has been considered to study the possibility of the existence of twin stars, i.e. stars with the same mass and different radii, as discussed in \cite{Gerlach:1968zz,Glendenning:1998ag,Schertler:2000xq,Benic:2014jia}. In particular, in \cite{Benic:2014jia}, high mass twin stars were obtained within the NJL model with eight quark terms.

As a preliminary study, we have carried out an analysis of the effects of the vector term and tensor term couplings on the properties of the quark branch of the hybrid stars, keeping in mind the constraints imposed by present neutron star (NS) observations, in particular, high mass NS.

First, we have discussed the influence of both couplings on the chiral and spin condensates and identified the region of phase space where they are nonzero. 
%It was shown that the appearance of the spin condensate  is correlated with a strong reduction of the dynamical mass, indicating a close competition between the chiral condensate and the spin condensate. 
It was shown that the spin condensate appears only after $M\to0$ with no coexistence. 
In addition, it was shown that increasing the vector coupling  shifts the relevant transitions towards higher chemical potentials. The tensor term  favors the spin-polarized phase, whereas the vector term  delays its onset in chemical potential.

Next, the effect of these condensates on the properties of neutron stars was calculated and discussed. For the hadron branch, we considered an RMF model with acceptable nuclear matter properties \cite{Fortin:2016hny}, but stiff enough to favor a transition to quark matter. An analysis that considers other hadronic models is postponed to the future. 

Twin stars were obtained for medium to large tensor coupling, with their mass determined by the magnitude of the vector term coupling. However, a very strong vector coupling disfavors the existence of twin stars because the transition from hadron to quark matter does not present a cusp \cite{Alford:2013aca}. With an adequate choice
of the strength of the vector channel, maximum mass configurations on the order of two-solar masses were generated.
The compact object in the supernova  remnant HESS J1731-347 \cite{Doroshenko:2022nwp} would be compatible with a hybrid star with a spin condensate for small values of the vector coupling. The interesting feature of these twin stars is the fact that the hybrid star would have  a small radius and could present a strong magnetic moment on the order of 10$^{18}$ G or larger  \cite{Matsuoka:2016bda}.
The present work is an exploratory study. In the future, a Bayesian inference will be developed to gain a deeper understanding of the properties of the twin stars and their compatibility with present observations.
%
%\bigskip
%

\begin{acknowledgements}
This work was partially supported by national funds from FCT (Fundação para a Ciência e a Tecnologia, I.P, Portugal) under project UID/04564/2025, identified by DOI 10.54499/UID/04564/2025, and project  2024.16290.PEX identified by DOI  identifier 10.54499/2024.16290.PEX. Conselho Nacional de Desenvolvimento Científico e Tecnológico
(CNPq), Grant No. 200037/2026-9 (W.R.T.).
This study was financed, in part, by the São Paulo Research Foundation (FAPESP), Brasil. Process Number
 2025/18927-0 (W.R.T.).
\end{acknowledgements}
\bibliographystyle{apsrev4-1}
\bibliography{spin_cond}
 \end{document}